\documentclass[11pt,aps,superscriptaddress,nofootinbib,longbibliography]{revtex4-2}
\usepackage{amsmath,amssymb}
\usepackage{graphicx}
\usepackage[colorlinks=true,linkcolor=blue,citecolor=blue,urlcolor=blue]{hyperref}
\usepackage{ulem}
\usepackage{cancel}

\graphicspath{{figures/}}
\newcommand{\hp}{\hat\psi}
\newcommand{\hpd}{\hat\psi^\dagger}
\newcommand{\dd}{\mathrm{d}}
\newcommand{\cH}{\mathcal{H}}
\newcommand{\cE}{\mathcal{E}}

\begin{document}
\raggedbottom

\title{The classical limit of the Schr\"odinger--Poisson system and N-body simulations}

\author{Daniel Frolovsky}
\affiliation{Institute for Theoretical Physics, Utrecht University, Princetonplein 5, 3584 CC Utrecht, the Netherlands}
\affiliation{Dutch Institute for Emergent Phenomena, the Netherlands}
\author{Tomislav Prokopec}
\affiliation{Institute for Theoretical Physics, Utrecht University, Princetonplein 5, 3584 CC Utrecht, the Netherlands}

\begin{abstract}
In the non-relativistic limit a scalar field coupled to gravity obeys the Schr\"odinger--Poisson (SP) equations, which for $\hbar\to0$ reduce to the Vlasov--Poisson equations solved by N-body simulations. We test this numerically in the non-linear regime of structure formation. We solve the classical SP equation for an initial squeezed state in boxes of $50\,h^{-1}$Mpc and $25\,h^{-1}$Mpc, from the same realisations of the initial density and velocity fields as the N-body code Gadget-4, approach the limit $\hbar\to0$ by raising the mass of the scalar, and compare the matter power spectrum and bispectrum at $z=3$. The power spectra and bispectra of the two methods agree up to $k\approx2 h$/Mpc within the systematic and statistical uncertainties. This sets the stage for the investigations of quantum and relativistic effects as well as of production mechanisms in the formation of large scale structures.
\end{abstract}

\maketitle

\section{Introduction}
All the evidence for dark matter is gravitational \cite{CSZ,BT}. Gravity alone reveals little of what dark matter is, and the masses of the proposed candidates range over some ninety orders of magnitude, from ultralight bosons of $10^{-22}$~eV to primordial black holes of tens of solar masses \cite{BT}. Dark matter particles have been searched for at colliders \cite{BD} and in direct-detection experiments \cite{APPEC,LZ} for decades, so far without a confirmed signal. If the non-gravitational interactions of dark matter with ordinary matter are too weak for any detector, what we learn about it must come from its gravitational effects. If a candidate is detected directly or produced at a collider, these effects give an independent test of it.

The large-scale structure of the Universe is one of these effects, and it may retain some of the microscopic properties of dark matter, such as the mass and spin of its particles and the mechanism that produced them. For a given candidate these properties are known; how strongly they are imprinted on the large-scale structure is not. Here we set up the field theory and the numerical method with which this imprint can be examined. The large-scale structure can be mapped in detail over large volumes, with enough statistics to measure the power spectrum and higher-order correlators such as the bispectrum, which could single out, or constrain, classes of dark matter candidates and the way they were produced. The data are growing quickly: DESI has measured the clustering of more than 14 million galaxies and quasars~\cite{DESI}, Euclid is imaging about $14\,000$~deg$^2$ of extragalactic sky~\cite{Euclid}, and the Legacy Survey of Space and Time will add to them soon~\cite{LSST}.

Structure formation in cold dark matter (CDM) is usually modelled with N-body simulations, which solve the classical Vlasov--Poisson system with the phase-space density sampled by particles \cite{AH}. The Vlasov equation contains no effects of order $\hbar$, the Schr\"odinger--Poisson (SP) system includes them. Widrow and Kaiser \cite{WK} noticed that the SP system can describe gravitational structure formation. It has since been developed into an alternative to N-body simulations that has no shot noise or force softening and carries the phase-space information in a three-dimensional field \cite{UKH,KVS,GK18,Mocz,GKR,AH}. Friedrich and Prokopec~\cite{FP} derived the SP system as an equation for the field operator from the action of a scalar field coupled to gravity, retaining the leading-order terms in a controlled non-relativistic expansion and treating gravity in the linear approximation, with only its constraint sector included.
The best known case in which order $\hbar$ corrections matter is fuzzy dark matter, an ultralight scalar with $m\sim10^{-22}$~eV, whose finite mass suppresses the growth of structure on small scales \cite{HBG,MS}. The de Broglie wavelength of such a particle, $\lambda_{\rm dB}=2\pi\hbar/(mv)$, is about $1$~kpc at $v=100$~km/s. Below this scale the wave nature of the field becomes prominent: its gradient energy resists gravitational collapse and crossing streams interfere~\cite{HOTW,Mocz}.

Two limits connect these descriptions. The non-relativistic limit, $\hbar\|\nabla\|\ll mac$, taken together with the adiabatic limit, $\hbar H\ll mc^2$, leads from the scalar field to the SP system for the field operator \cite{FP}. The classical limit $\hbar\to0$ takes the Wigner transform of the two-point function to a solution of the Vlasov--Poisson system \cite{WK,UKH}; the corrections are proportional to $\hbar^2$ \cite{FP}. Whether the non-linear statistics of the classical SP solution converge to those of N-body simulations is a quantitative question. In three dimensions, SP and N-body simulations started from the same initial conditions were compared for fuzzy dark matter in boxes of up to $20\,h^{-1}$Mpc \cite{MS,LHB}, but no quantitative agreement was established. 

In this Letter we make this agreement quantitative. We solve the classical SP equation for a squeezed state in a cosmological volume, take the limit $\hbar\to0$, and compare the non-linear matter power spectrum and bispectrum with N-body simulations started from the same initial density and velocity fields, set deep in the linear regime with the linear spectrum from CLASS \cite{CLASS}. In the field theory the state of dark matter enters through the correlators of the quantum field $\hp$, which is characterized by equal time n-point functions. Thus $\langle\hat\psi(t, \boldsymbol y)\rangle=\psi(t, \boldsymbol y)$ is the classical field, the Wigner transform of the two-point function $\langle\hpd(t, \boldsymbol  y)\hp(t, \boldsymbol x)\rangle$ is the phase-space density, which in the classical limit reduces to the Boltzmann distribution function \cite{FP}, etc.  The N-body method instead solves the Vlasov-Poisson equations. Its phase-space density is a classical probability distribution, such that crossing streams add their densities without interference.  Initially the flow is a single stream everywhere \cite{MS}. The N-body particles then sample $f\mathrel{{\color{red}\propto}}n\,\delta^3(\boldsymbol p- \boldsymbol p_i)$, and in the SP description the Wigner transform has the same density $n$ and  momentum $\boldsymbol p_i$. Both descriptions start from the same density and velocity fields. In this letter we show that the SP dynamics approaches the collisionless dynamics of N-body simulations as $\hbar\to0$.

\section{The field equation}\label{sec:field}

The dark matter is a real scalar field of mass $m$ coupled to gravity. Following Ref.~\cite{FP}, we write its action in ADM variables, keep the scalar metric perturbations $\Phi_G$ and $\Psi_G$ of the longitudinal gauge to linear order, and take the non-relativistic and adiabatic limits by a canonical transformation and a non-local field redefinition (see Appendix~A). For momenta small compared with $mc$, $\hbar\|\nabla\|\ll mac$, and a rest-mass frequency large compared with the expansion rate, $\hbar H\ll mc^2$, the action becomes
\begin{equation}
\begin{split}
S_\psi\approx{}&\int\!\dd\eta\int\!\dd^3x\Big[i\hbar\,\psi^\dagger\partial_\eta\psi
+\psi^\dagger\Big(\frac{\hbar^2\nabla^2}{2ma}-ma\Phi_G\Big)\psi\Big]
\,,
\end{split}
\label{eq:Snr2}
\end{equation}
in conformal time $\eta$ and comoving coordinate $\boldsymbol x$.
 Terms that oscillate with the frequency $2mc^2/\hbar$ (Zitterbewegung), much faster than everything else, average out and have been dropped. Here $\Phi_G$ is the time-like gravitational potential, such that any dependence on
 the spatial gravitational potential $\Psi_G$ drops out in the non-relativistic limit. The speed of light has left the dynamics and sets only the conditions of validity of the non-relativistic and adiabatic limits. 

\medskip
\noindent
{\bf Canonical quantization.}  From~(\ref{eq:Snr2}) the canonical momentum is
 $\hat{\pi}_\psi = i\hbar \hat{\psi}^\dagger$, implying 
 the canonical commutator, 
 $[\hp(\eta,\boldsymbol x),\hpd(\eta,\boldsymbol y)]
               = \delta^3(\boldsymbol x\!-\!\boldsymbol y)$.
 The operator equation of motion for $\hat{\psi}$ is a Schr\"odinger-like field equation,
\begin{equation}
i\hbar\,\partial_\eta\hp(\eta,\boldsymbol x)
      =-\frac{\hbar^2\nabla^2}{2ma}\hp(\eta,\boldsymbol x)
 +ma\hat{\Phi}_G(\eta,\boldsymbol x)\,\hp(\eta,\boldsymbol x)
 \,,
\label{eq:schr}
\end{equation}
which closes when supplied with a Poisson equation for $\hat{\Phi}_G$,
\begin{equation}
\begin{split}
\nabla^2\hat{\Phi}_G={}&\frac{4\pi Gm}{a}\big(\hpd\hp-n_0\big)
\,,
\end{split}
\label{eq:poisson 0}
\end{equation}
where $n_0(\eta)=\langle\hpd(\eta,\boldsymbol x)\hp(\eta,\boldsymbol x)\rangle$ is the comoving number density,
and $\langle\cdot\rangle = {\rm Tr}[\hat\rho(\eta)\cdot]$, with $\hat\rho(\eta)$ the density operator. We adopted normal ordering of operators in~(\ref{eq:schr})--(\ref{eq:poisson 0}). One simple example of $\hat\rho(\eta)$ is the pure state $\hat\rho(\eta)=|\psi(\eta)\rangle\langle \psi(\eta)|$, where $|\psi(\eta)\rangle$ is the eigenstate of the field operator, $\hat\psi(\eta,\mathbf{x})|\psi(\eta)\rangle
 =\psi(\eta,\mathbf{x})|\psi(\eta)\rangle$. The density
$n_0$ in~(\ref{eq:poisson 0}) is independent on $\mathbf{x}$ because of the spatial translation invariance of the state $\hat\rho$. Notice that 
it is necessary to quantize the gravitational constraint equation~(\ref{eq:poisson 0}), as in the semiclassical limit, in which
$\nabla^2\langle \hat{\Phi}_G\rangle\equiv \nabla^2\Phi_G =0$, matter decouples from gravity.
Quantization generates correlations between matter and gravity, such as
$\langle\hat{\Phi}_G(\eta,\boldsymbol x)\,\hp(\eta,\boldsymbol x)\rangle\neq 0$,
which are absent in the semiclassical approximation.

In order to investigate the classical stochastic limit of~(\ref{eq:schr}) it is convenient to introduce the distribution operator as a Wigner transform of the composite field operator,
\begin{equation}
\begin{split}
\hat f(\eta,\boldsymbol X,\boldsymbol p)
\equiv{}
\int \dd^3r\,e^{-i\boldsymbol r\cdot\boldsymbol p/\hbar}
\,\hpd(\eta,\boldsymbol X\!-\!\boldsymbol r/2)
            \hp(\eta,\boldsymbol X\!+\!\boldsymbol r/2)
\,.
\end{split}
\label{eq:wigner}
\end{equation}
It obeys an equation whose expansion in $\hbar$, the gradient expansion, begins with the quantum kinetic equation for dark matter,
\begin{eqnarray}
\frac{\partial \hat f}{\partial\eta}
= -\frac{p_k}{ma}\frac{\partial \hat f}{\partial X^k}+\frac{ma}{2}\,
\biggl\{\frac{\partial\hat \Phi_G}{\partial X^k},
\frac{\partial \hat f}{\partial p_k}\biggr\}
-\frac{\hbar^2}{48}\,ma\,\biggl\{
\frac{\partial^3\hat \Phi_G}{\partial X^i\partial X^j\partial X^k}
,\frac{\partial^3\hat  f}{\partial p_i\partial p_j\partial p_k}
\biggr\}+O(\hbar^4)
\,,
\label{eq:vlasov}
\end{eqnarray}
where the anticommutators arise from commuting $\hat\Phi_G$ with the field,
according to
$\bigl[\hat\Phi_G(\eta,\mathbf{y}),\hat\psi(\eta,\mathbf{x})\bigr]\\=\frac{Gm}{a}\frac{\hat\psi(\eta,\mathbf{x})}{\|\mathbf{y}\!-\!\mathbf{x}\|}$. Note that $\hat f$ in~(\ref{eq:wigner}) is hermitian,
and its equation of motion~(\ref{eq:vlasov}) is hermitian as well. Taking the classical limit of~(\ref{eq:vlasov}) involves two steps:
\begin{enumerate}
    \item Taking the classical stochastic limit, in which operator-ordering effects become negligible;
    \item Neglecting higher-order derivative terms, which are suppressed by powers of $\hbar^2$.
\end{enumerate}

\noindent
{\it Step 1.} The obstacle to freely ordering operators arises from their nonvanishing commutators. Thus, neglecting 
operator ordering effects is justified~\cite{AB,Berges,Pol,EZKA} when,~\footnote{Equation~(\ref{eq:vlasov}) can be equivalently written as, 
\begin{eqnarray}
\frac{\partial \hat f}{\partial\eta}
-\frac{p_k}{ma}\frac{\partial \hat f}{\partial X^k}+ma\,
\frac{\partial\hat \Phi_G}{\partial X^k}
\frac{\partial \hat f}{\partial p_k}
 - 4\pi i \hbar Gm^{\!2}\!\!\int\!\frac{\dd^3q}{(2\pi\hbar)^3}
 \frac{\hat f(\eta,\mathbf{X},\mathbf{q})}{\|\mathbf{p}-\mathbf{q}\|^2}
-\frac{\hbar^2}{24}\,ma\,
\frac{\partial^3\hat \Phi_G}{\partial X^i\partial X^j\partial X^k}
\frac{\partial^3\hat  f}{\partial p_i\partial p_j\partial p_k}
+O(\hbar^4)
\,,
\label{eq:vlasov 2}
\end{eqnarray}
where we dropped a singular term which vanishes in dimensional regularization.
The term generated by the nonvanishing commutator is $\propto \hbar$,
and it vanishes in the classical limit when $\hbar\rightarrow 0$.
    }
\begin{eqnarray}
 \bigl\langle \bigl\{\hat\psi^\dagger(\eta,\mathbf{x}), \hat\psi(\eta,\mathbf{y}) \bigr\}\bigr\rangle 
         \gg
    \bigl[\hat\psi(\eta,\mathbf{x}), \hat\psi^\dagger(\eta,\mathbf{y}) \bigr] 
     =\,\delta^3(\mathbf{x}-\mathbf{y})
\,,
\label{classical stochastic limit}
\end{eqnarray}
together with analogous inequalities for higher-order correlators. These conditions are satisfied when the occupation numbers per state are sufficiently large, as is amply the case for the large-scale structure of the Universe.
The criterion~(\ref{classical stochastic limit}), however, inevitably breaks down at sufficiently short distances. The QFT description presented here should therefore be understood as a renormalized effective field theory, in which the higher-derivative terms required for renormalization have been neglected.

\medskip
\noindent
{\it Step 2.} The term proportional to $\hbar^2$ in~(\ref{eq:vlasov}) represents the leading quantum gradient correction. Only even powers of $\hbar$ appear in the gradient expansion, whereas the free-streaming term in the first line of Eq.~(\ref{eq:vlasov}) is exact. The quantum correction is suppressed when $\hat f$ varies slowly over the characteristic momentum scale $\hbar/\ell_\Phi$, where $\ell_\Phi$ denotes the characteristic length scale over which $\hat\Phi_G$ varies. Equivalently, this condition requires the de Broglie wavelength 
$\lambda_{\rm dB}=2\pi\hbar/\|\mathbf{p}\|$ to be much smaller than $\ell_\Phi$. In this regime, the Schr\"{o}dinger-like description in Eq.~(\ref{eq:schr}) and the Vlasov description become equivalent.
Conversely, when $\lambda_{\rm dB}\gtrsim\ell_\Phi$, 
the wave-like nature of the field becomes increasingly important, leading to pronounced interference patterns~\cite{UKH,Mocz} and, consequently, to the suppression of structure formation.

Neglecting all terms of order $\mathcal{O}(\hbar)$ and higher in~(\ref{eq:vlasov}) yields the standard Vlasov equation for the classical stochastic distribution function $\hat f$,
\begin{eqnarray}
\frac{\partial \hat f}{\partial\eta}+\frac{p_k}{ma}\frac{\partial \hat f}{\partial X^k}
-ma\frac{\partial\hat \Phi_G}{\partial X^k}\frac{\partial \hat f}{\partial p_k}
=0
\,.
\label{eq:vlasov: classical}
\end{eqnarray}
It is essential, however, to retain both $\hat f$ and $\hat\Phi_G$ as classical stochastic fields in order to reproduce the correct correlation functions of large-scale structure. In particular, replacing the gravitational field by its expectation value, as in a semiclassical approximation to the gravitational sector, would yield $\langle\hat\Phi_G\rangle=0$. This would eliminate the gravitational fluctuations responsible for mediating the interaction with matter, effectively decoupling gravity from the matter dynamics.

In Fourier space, $\hat\psi(\eta,\boldsymbol x)=\int\frac{\dd^3q}{(2\pi)^3}e^{i\boldsymbol q\cdot\boldsymbol x}\hat\psi(\eta,\boldsymbol q)$, Eq.~\eqref{eq:schr} reads
\begin{equation}
\begin{split}
i\hbar\,\partial_\eta\hat\psi(\eta,\boldsymbol q)={}&\frac{\hbar^2q^2}{2ma}\hat\psi(\eta,\boldsymbol q)
+ma\int\frac{\dd^3k}{(2\pi)^3}\hat\Phi_G(\eta,\boldsymbol k)\,
          \hat\psi(\eta,\boldsymbol q-\boldsymbol k).
\end{split}
\label{eq:schrp}
\end{equation}
The free solution is $\hat\psi(\eta,\boldsymbol q)=e^{-i\hbar q^2\tau(\eta,\eta_i)/2m}\hat\psi(\eta_i,\boldsymbol q)$ with
\begin{equation}
\tau(\eta,\eta')=\int_{\eta'}^{\eta}\frac{\dd\eta''}{a(\eta'')},
\label{eq:tau}
\end{equation}
and \eqref{eq:schrp} is equivalent to the Yang-Feldman integral equation,
\begin{equation}
\begin{split}
\hat\psi(\eta,\boldsymbol q)
&= e^{-i\hbar q^2\tau(\eta,\eta_i)/2m}\hat\psi(\eta_i,\boldsymbol q)\\
&-\frac{im}{\hbar}\int_{\eta_i}^{\eta}\!\dd\eta'\,a(\eta')\,e^{-i\hbar q^2\tau(\eta,\eta')/2m}
\int\frac{\dd^3k}{(2\pi)^3}\hat\Phi_G(\eta',\boldsymbol k)\,\hat\psi(\eta',\boldsymbol q-\boldsymbol k)
\,.
\end{split}
\label{eq:inteq}
\end{equation}
The gravitational potential is determined by the Hamiltonian constraint. Using the relation between the cold dark matter density and its number density, 
$\rho_c(\eta) =-a^{-1}\langle\delta \hat S_\psi/\delta\hat \Phi_G(\eta,\boldsymbol x)\rangle \approx mn_0(\eta)$, together with the Friedmann equation, $H_0^2=8\pi G\rho_0/3$, we obtain, in $\Lambda$CDM,
\begin{equation}
n_0=\frac{3H_0^2\Omega_c}{8\pi Gm}
\,,
\label{eq:rho0}
\end{equation}
where $\Omega_c$ is the fractional energy density of cold dark matter.
In the sub-Hubble limit,
\begin{equation}
O\Big(\frac{\cH^2}{c^2\|\Delta\|},\frac{\cH'}{c^2\|\Delta\|}\Big)=\varepsilon_{H/k}\ll 1
\,,
\label{eq:subH}
\end{equation}
the constraint for the potential of the scalar is Poisson's equation (the baryons are added below),
\begin{equation}
\begin{split}
\hat\Phi_G(\eta,\boldsymbol k)
 =-\frac{4\pi Gm}{ak^2}\!\int\frac{\dd^3q}{(2\pi)^3}\!
\hpd(\eta,\boldsymbol q)\hp(\eta,\boldsymbol k\!-\!\boldsymbol q)
\quad\!(\boldsymbol k\neq0)
\,.
\end{split}
\label{eq:poisson}
\end{equation}
Inserting~\eqref{eq:poisson} into \eqref{eq:inteq} gives the self-consistent equation for the field,
\begin{equation}
\begin{split}
\!\!\hp(\eta,\boldsymbol q)
={}&e^{-i\hbar q^2\tau(\eta,\eta_i)/2m}\hp(\eta_i,\boldsymbol q)
\\
&\hskip -0.45cm
+\frac{4\pi i Gm^2}{\hbar}\!\int_{\eta_i}^{\eta}\!\dd\eta'\,e^{-i\hbar q^2\tau(\eta,\eta')/2m}
\!\int_{\boldsymbol k\neq0}\frac{\dd^3k}{(2\pi)^3}\frac{1}{k^2}\!\int\frac{\dd^3l}{(2\pi)^3}
\hpd(\eta',\boldsymbol l)\hp(\eta',\boldsymbol k\!-\!\boldsymbol l)
                \hp(\eta',\boldsymbol q\!-\!\boldsymbol k)
\,,\!\!\!
\end{split}
\label{eq:sc}
\end{equation}
which is the Yang-Feldman form of the operator equation of motion,
\begin{equation}
i\hbar\,\partial_\eta\hp=-\frac{\hbar^2\nabla^2}{2ma}\hp
 +4\pi Gm^2\Big[\frac{1}{\nabla^2}(\hpd\hp-n_0)\Big]\hp
\label{eq:eom}
\end{equation}
of the action (50) of Ref.~\cite{FP}, in our normalisation of $\hp$ and with the terms containing relativistic corrections $\propto\cE^2\hat\psi^2$ dropped. Note that $\nabla^{-2}n_0=0$ in dimensional regularization.

\section{Solution for a squeezed initial state}
\label{sec:state}

The number density in Fourier space and the corresponding density contrast are defined as:
\begin{equation}
\begin{gathered}
\hat n(\eta,\boldsymbol k)=\int\frac{\dd^3q}{(2\pi)^3}\,
\hpd(\eta,\boldsymbol q)\hp(\eta,\boldsymbol k-\boldsymbol q)
\,,\\
\hat\delta(\eta,\boldsymbol k)=\frac{\hat n(\eta,\boldsymbol k)}{n_0}\quad(\boldsymbol k\neq0)
\,.
\end{gathered}
\label{eq:n}
\end{equation}
The initial state is characterized by the primordial curvature perturbation $\hat{\mathcal R}$, which is a Gaussian random field with power spectrum $P_{\mathcal R}$. The squeezing of $\hat{\mathcal R}$ generated during inflation is inherited by the dark matter and thereby imprinted in its initial state. The resulting matter power spectrum, $P_m$, is defined through the two-point correlation function of the density contrast,
\begin{equation}
\big\langle\hat\delta^\dagger(\eta,\boldsymbol k)
\hat\delta(\eta,\boldsymbol k')\big\rangle
 = (2\pi)^3\delta^3(\boldsymbol k-\boldsymbol k')P_m(\eta,k)
 \,.
\label{eq:Pm}
\end{equation}

\medskip
At the initial time, we write the dark matter field as,
\begin{equation}
\hat \psi_i(\boldsymbol x)=\big\{n_0[1+\hat \delta_i(\boldsymbol x)]\big\}^{1/2}e^{i\hat S_i(\boldsymbol x)/\hbar}
\,,
\quad\; 
\nabla \hat S_i=ma_i\hat {\boldsymbol v}_i
\,,
\label{eq:ss}
\end{equation}
where $\hat\delta_i$ and $\hat\theta_i=\nabla\cdot\hat{\boldsymbol v}_i$ denote the initial dark matter density contrast and velocity divergence, respectively (we assume that the initial velocity field is irrotational, {\it i.e.} $\nabla\times\hat{\boldsymbol v}_i=0$).
Using the standard assumption that only the growing mode is present initially, the two are related by
$\hat\theta=-\mathcal{H}f_g\hat\delta$, where $f_g(\eta)$ is the linear growth rate. It then follows that
$\hat S_i=-m(a\mathcal{H}f_g)_i\nabla^{-2}\hat\delta_i$.
Consequently, specifying the initial density contrast uniquely determines the phase of the field. In particular, once ${\rm Re}[\hat\psi_i]$ is sampled from the initial distribution specified by~(\ref{eq:ss}), its imaginary part is fixed by the growing-mode condition.

\begin{figure}[t]
\centering
\includegraphics[width=0.49\textwidth]{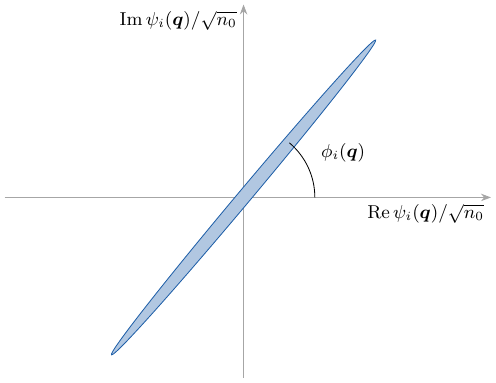}
\vskip -0.2cm
\caption{A single standing-wave mode $\boldsymbol q\neq0$ of the initial field in the complex plane, to linear order. A perturbation along the real axis, drawn from a Gaussian distribution, changes the density and one along the imaginary axis changes the phase. For the growing mode the two are perfectly correlated, so the perturbation fills a line tilted by the angle $\phi_i(\boldsymbol q)$ of Eq.~(\ref{eq:ss phase}).}
\label{fig: squeezed state}
\end{figure}

To linear order in the initial density contrast, Eq.~(\ref{eq:ss}) becomes, in Fourier space,
\begin{equation}
\frac{\hat \psi_i(\boldsymbol q)}{\sqrt{n_0}}
 =(2\pi)^3\delta^3(\boldsymbol q)
 +\frac12\hat \delta_i(\boldsymbol q)   
  +\frac{im(a\mathcal{H}f_g)_i}{\hbar\|\boldsymbol q\|^2}\hat\delta_i(\boldsymbol q)
             + \mathcal{O}(\hat \delta_i^2)
\,.
\label{eq:ss 2}
\end{equation}
Thus, up to the non-Gaussian corrections arising at order 
$\mathcal{O}(\hat\delta_i^2)$ , the initial field is in a Gaussian squeezed state ({\it cf.} Ref.~\cite{Belgacem:2022fui}). The corresponding squeezing angle $\phi_i$ is given by,
\begin{equation}
\tan\bigl(\phi_i(\boldsymbol q)\bigr)
     = \frac{2m(a\mathcal{H}f_g)_i}{\hbar\|\boldsymbol q\|^2}
     \,,\qquad (\boldsymbol{q}\neq 0)
\,,
\label{eq:ss phase}
\end{equation}
whereas the $\boldsymbol q=0$ mode describes the homogeneous classical condensate, which can be modeled as a highly occupied coherent state.
The squeezed state~(\ref{eq:ss 2}) is illustrated in figure~\ref{fig: squeezed state}. The perfect correlation between the amplitude and phase perturbations of the growing mode, apparent in Eq.~(\ref{eq:ss 2}), motivates the term {\it pencil state}. Such correlations have also been invoked in discussions of the quantum-to-classical transition of cosmological perturbations~\cite{Brandenberger:1992sr,Brandenberger:1992jh,Prokopec:1992ia,GP,PS}.

The initial-value problem thus reduces to sampling the initial field $\hat\psi_i$ from a nearly Gaussian distribution consistent with~(\ref{eq:ss}) and evolving it according to Eqs.~(\ref{eq:schr})--(\ref{eq:poisson 0}). Since the classical stochastic fields $\hat\psi$, $\hat\psi^\dagger$ and $\hat\Phi_G$ commute, these equations, or equivalently their integral formulation in~(\ref{eq:sc}), can be treated as classical equations of motion.

\section{Results}
\label{sec:results}

\begin{figure*}[t]
\centering
\includegraphics[width=1.0\textwidth]{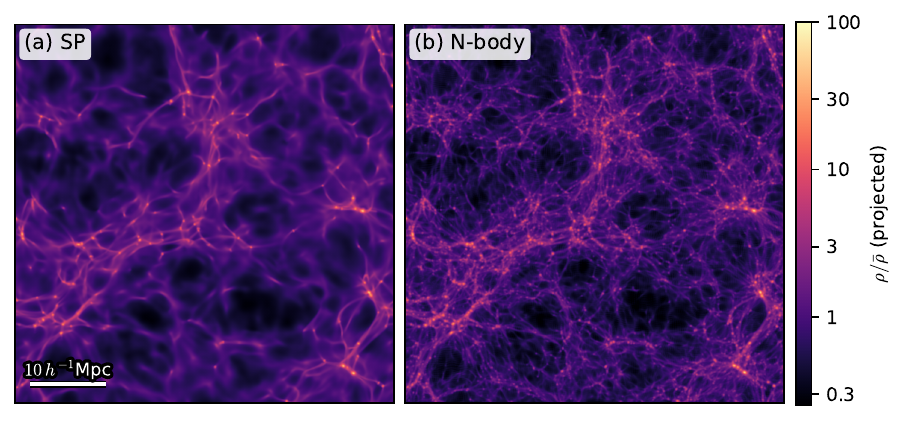}
\caption{Projected density $\rho/\bar\rho$ at $z=3$ in a $10\,h^{-1}$Mpc slab of the $50\,h^{-1}$Mpc box, from the same initial field: (a) SP at $m=6.6\times10^{-25}$~eV, (b) Gadget-4. The thin filaments and small haloes that differ between the panels lie at $k\gtrsim5\,h$/Mpc, beyond the scales of Figs.~\ref{fig:main} and~\ref{fig:bispec}.}
\label{fig:web}
\end{figure*}

\begin{figure}[t]
\centering
\includegraphics[width=\columnwidth]{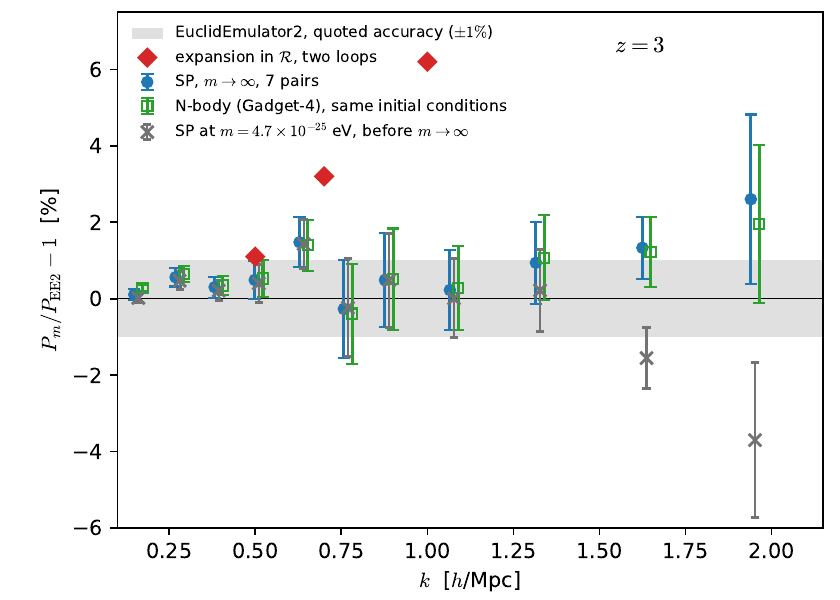}
\caption{Matter power spectrum at $z=3$ relative to EuclidEmulator2 \cite{EE2}; the grey band is its quoted 1\% accuracy. Circles: SP extrapolated to $m\to\infty$; crosses: SP at $m=4.7\times10^{-25}$~eV; squares: Gadget-4 \cite{G4} from the same initial conditions; diamonds: two-loop expansion in $\mathcal R$. Seven pairs of realisations in a $50\,h^{-1}$Mpc box.}
\label{fig:main}
\end{figure}

\begin{figure*}[t]
\centering
\includegraphics[width=1.0\textwidth]{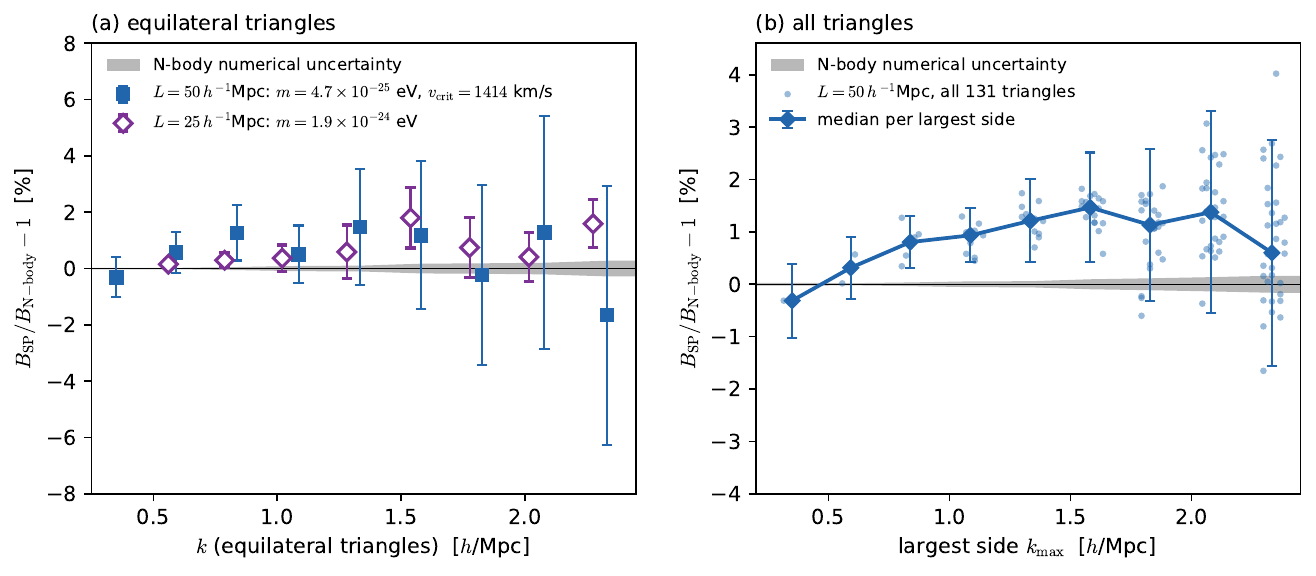}
\caption{Matter bispectrum of SP relative to Gadget-4 \cite{G4} at $z=3$, from the same initial density and velocity fields. (a) Equilateral triangles in a $50\,h^{-1}$Mpc box at $m=4.7\times10^{-25}$~eV (squares) and a $25\,h^{-1}$Mpc box at $m=1.9\times10^{-24}$~eV (diamonds). (b) All 131 triangle bins of the $50\,h^{-1}$Mpc box against their largest side, and their median. The error bars are the changes of $B$ in the last steps in mass and in $v_{\rm crit}$; in the $50\,h^{-1}$Mpc box they also include the terms for the initial conditions and the N-body resolution. Grey band: numerical uncertainty of the N-body bispectrum, half its change from $256^3$ to $384^3$ particles and its change with tighter accuracy settings, added in quadrature; it is 0.02 to 0.28\%, and in the $25\,h^{-1}$Mpc box the value of the larger box at the same $k$ is used.}
\label{fig:bispec}
\end{figure*}

We solve Eqs.~(\ref{eq:schr})--(\ref{eq:poisson 0}) from $z_i=50$ to $z=3$ in periodic boxes of $50\,h^{-1}$Mpc and $25\,h^{-1}$Mpc. The evolution is performed in the classical stochastic regime, in which the fields commute,
$[\hp(\eta,\boldsymbol x),\hpd(\eta,\boldsymbol y)]\rightarrow 0$, in the sense of Eq.~(\ref{classical stochastic limit}). We run the N-body code Gadget-4~\cite{G4} from the same realisations of the initial density and velocity fields. The SP dynamics depends on $\hbar$ and $m$ only through $\hbar/m$, the mass density being $m\hat\psi^\dagger\hat\psi$. Increasing $m$ at fixed $\hbar$ changes the solution as decreasing $\hbar$ at fixed $m$ would, and we approach the classical limit $\hbar\to0$ in this way: each run describes a scalar of definite mass, and the limit $m\to\infty$ is cold dark matter, whose collisionless dynamics the N-body code solves. The numerical method, the tests of the grid and of the dependence on the mass, and the error bars are described in Appendix~B.

Figure~\ref{fig:web} shows the projected matter density at $z=3$ in the larger box, from the same initial field for both methods. The two methods produce the same cosmic web of filaments and haloes. The panels differ in thin filaments and small haloes in that the SP system shows wavelike features, but these have effect on scales smaller than those of the statistics compared below.

Figure~\ref{fig:main} shows the matter power spectrum $P_m$ of Eq.~\eqref{eq:Pm} at $z=3$, averaged over seven pairs of realisations in the $50\,h^{-1}$Mpc box and plotted relative to EuclidEmulator2~\cite{EE2}. At $m=4.7\times10^{-25}$~eV the SP spectrum lies below the Gadget-4 spectrum at the largest wavenumbers. Extrapolated to $m\to\infty$, it differs from the Gadget-4 spectrum by at most 0.5\% up to $k\approx0.9\,h$/Mpc and by less than 2\% up to $k\approx2\,h$/Mpc. In the $25\,h^{-1}$Mpc box, at $m=1.9\times10^{-24}$~eV and without extrapolation, the two spectra differ by at most 1\% up to $k=3\,h$/Mpc (not shown).

The bispectrum is defined, like $P_m$ in Eq.~\eqref{eq:Pm}, by
\begin{equation}
\begin{split}
&\big\langle\hat\delta(\eta,\boldsymbol k_1)
          \hat\delta(\eta,\boldsymbol k_2)
                 \hat\delta(\eta,\boldsymbol k_3)\big\rangle
 =(2\pi)^3\delta^3(\boldsymbol k_1+\boldsymbol k_2+\boldsymbol k_3)
     \,B(\eta,k_1,k_2,k_3)
\,,\quad
\end{split}
\label{eq:B}
\end{equation}
and is again the average over $\hat{\mathcal R}$ of the bispectra of the classical solutions. We measure it with the FFT estimator of Refs.~\cite{Scocc,Sef}. Figure~\ref{fig:bispec} shows the bispectrum of SP relative to that of Gadget-4 at $z=3$: panel (a) for equilateral triangles in both boxes, panel (b) for all triangle bins of the $50\,h^{-1}$Mpc box against their largest side $k_{\max}$. The two bispectra differ by less than 2\% for equilateral triangles and by less than 1.5\% in the median over all triangle shapes. The error bars measure the remaining dependence of $B$ on the mass and on the grid (Appendix~B).

\section{Conclusions}
\label{sec:concl}

Following Refs.~\cite{WK,FP}, we derive the classical nonrelativistic limit of ultralight scalar dark matter, treating gravity in the linear approximation and retaining only its constraint sector, described by the gravitational potentials. This limit involves several successive approximations:
\begin{enumerate}
\item[$\bullet$] Nonrelativistic limit: taking $c\rightarrow\infty$;
\item[$\bullet$] Classical stochastic limit: treating the quantum fields as commuting stochastic fields;
\item[$\bullet$] Work at leading adiabatic order: $\hbar H\ll mc^2$;
\item[$\bullet$] Neglect of higher-order gradient corrections: discarding terms of order $\hbar^2$ and higher;
\item[$\bullet$] Initial-state prescription: choosing a Gaussian initial state corresponding to the growing mode, which can be modeled as a squeezed state.
\end{enumerate}
We have compared the classical stochastic Schr\"{o}dinger-Poisson (SP) dynamics with the collisionless dynamics of N-body simulations through the non-linear matter power spectrum and bispectrum. The SP equation was solved for an initial squeezed state in boxes of $50\,h^{-1}$Mpc and $25\,h^{-1}$Mpc, from the same realisations of the initial density and velocity fields as the N-body code Gadget-4, and the classical limit $\hbar\to0$ was approached by raising the mass of the scalar at fixed $\hbar$. 
At $z=3$ the two dynamics reproduce the same nonlinear structures, within the systematic and statistical uncertainties. More concretely,
they differ at the level of one per cent in both statistics. The power spectra differ by at most 0.5\% up to $k\approx0.9\,h$/Mpc and by less than 2\% up to $k\approx2\,h$/Mpc in the larger box, and by at most 1\% up to $k=3\,h$/Mpc in the smaller one; the bispectra differ by less than 2\% for equilateral triangles and by less than 1.5\% in the median over all triangle shapes.

Several open questions remain for future investigation. First, how sensitive is structure formation to the choice of initial conditions? This question could be explored by considering more general Gaussian initial states and by incorporating small non-Gaussianities (see~\cite{Kalia} for a preliminary study). Such investigations could also provide insights into the mechanism responsible for dark matter production.
Second, the quantum gradient corrections of order $\hbar^2$ and higher suppress the growth of structure on small scales for the squeezed state studied here. How does their effect depend on the initial state, and how does it combine with the corrections to the other approximations listed above? Finally, what is the impact of relativistic corrections associated with finite speed of light $c$?

\begin{acknowledgments}
This work was funded by the NWA ORC programme {\it Emergence at All Scales.}
T.P. is supported by the NWO grant {\it The Magnetic Universe,} OCENW.XL.23.147.
\end{acknowledgments}

\appendix
\section{Appendix A: the non-relativistic action}
\label{app:action}

We follow Ref.~\cite{FP} but keep the speed of light $c$. For the line element $\dd s^2=-N^2c^2\dd t^2+\gamma_{ij}(\dd x^i+N^i\dd t)(\dd x^j+N^j\dd t)$, the action of a real scalar field $\phi$ of mass $m$ in ADM variables is,
\begin{equation}
\begin{split}
S_\phi={}&\int_{t_1}^{t_2}\!\dd t\int_{\Sigma_t}\!\dd^3x\Big[\Pi_\phi\dot\phi-\frac{N}{2}\gamma^{1/2}\Big(c^2\gamma^{-1}\Pi_\phi^2
+\gamma^{ij}\partial_i\phi\partial_j\phi+\frac{m^2c^2}{\hbar^2}\phi^2\Big)
 - N_i\Pi_\phi\partial^i\phi\Big]
 \,,
\end{split}
\label{eq:SADM}
\end{equation}
where $N$ and $N^i$ are the lapse and shift, $\gamma_{ij}$ the spatial metric and $\Pi_\phi$ the canonical momentum of $\phi$. Scalar gravitational perturbations in longitudinal gauge, linearised in a small parameter $\varepsilon_g^2$,
\begin{equation}
\begin{gathered}
N=\bar N\Big(1+\frac{\Phi_G}{c^2}\Big),\quad N^i=0
\,,
\qquad
\gamma_{ij}=a^2\delta_{ij}\Big(1-\frac{2\Psi_G}{c^2}\Big)
\,,
\qquad
O\Big(\frac{\Phi_G}{c^2},\frac{\Psi_G}{c^2}\Big)=\varepsilon_g^2\ll1
\,,
\end{gathered}
\label{eq:gauge}
\end{equation}
give
\begin{equation}
\begin{split}
S_\phi\approx{}&\int_{t_1}^{t_2}\!\dd t\int_{\Sigma_t}\!\dd^3x\Big[\Pi_\phi\dot\phi-\frac12\bar N\Big(1+\frac{\Phi_G}{c^2}\Big)
\Big(c^2a^{-3}\Big[1+\frac{3\Psi_G}{c^2}\Big]\Pi_\phi^2\\
&\hskip 1.8cm
+a\Big[1-\frac{\Psi_G}{c^2}\Big]\delta^{ij}\partial_i\phi\partial_j\phi
+a^3\Big[1-\frac{3\Psi_G}{c^2}\Big]\frac{m^2c^2}{\hbar^2}\phi^2\Big)\Big]
\,.
\end{split}
\label{eq:Slin}
\end{equation}
where $\Phi_G$ and $\Psi_G$ are the two gravitational potentials.
In conformal time, $a\,\dd\eta=\bar N\dd t$, the canonical transformation
\begin{equation}
\phi_c\equiv a\phi,\qquad \Pi^c_\phi\equiv a^{-1}\Pi_\phi+\frac{\cH a}{c^2}\,\phi,
\label{eq:canon}
\end{equation}
brings \eqref{eq:Slin}, up to boundary terms, to
\begin{eqnarray}
S_{\phi_c}&\!=\!&\int_{\eta_1}^{\eta_2}\!\dd\eta\int_{\Sigma_\eta}\!\dd^3x
  \bigg[\Pi^c_\phi\phi_c'
-\frac12\bigg\{c^2\Big[1+\frac{\Phi_G+3\Psi_G}{c^2}\Big](\Pi^c_\phi)^2
-2\,\frac{\Phi_G+3\Psi_G}{c^2}\,\cH\phi_c\Pi^c_\phi
\label{eq:Sc}
\\
&&\hskip -0.8cm
+\,\Big[1+\frac{\Phi_G-\Psi_G}{c^2}\Big]\delta^{ij}\partial_i\phi_c\partial_j\phi_c
+\Big[1+\frac{\Phi_G-3\Psi_G}{c^2}\Big]\frac{m_{\rm eff}^2c^2}{\hbar^2}\phi_c^2
+\big[(\cH'+2\cH^2)\Phi_G-3\cH'\Psi_G\big]\frac{\phi_c^2}{c^4}
\bigg\}
\bigg]
\,,
\nonumber
\end{eqnarray}
with the effective mass-squared,
\begin{equation}
m_{\rm eff}^2\equiv m^2a^2-\frac{\hbar^2}{c^4}\big(\cH'+\cH^2\big)
\,.
\label{eq:meff}
\end{equation}
The non-relativistic field is defined by the non-local field redefinition,
\begin{equation}
\begin{gathered}
\psi\equiv\frac{1}{\sqrt{2\hbar c}}\,\cE^*\hat\Omega^{1/2}\big(\phi_c+i\hbar c\,\hat\Omega^{-1}\Pi^c_\phi\big)
\,,\\
\hat\Omega\equiv\sqrt{m_{\rm eff}^2c^2-\hbar^2\Delta},\\
\cE(\eta)\equiv\exp\Big(-\frac{i}{\hbar}\int^\eta m_{\rm eff}(\bar\eta)\,c^2\,\dd\bar\eta\Big)
\,,
\end{gathered}
\label{eq:psi}
\end{equation}
with inverse
\begin{eqnarray}
\phi_c=\sqrt{\frac{\hbar c}{2\hat\Omega}}\big(\cE\psi+\cE^*\psi^*\big)
\,,
\qquad
\Pi^c_\phi=-i\sqrt{\frac{\hat\Omega}{2\hbar c}}\big(\cE\psi-\cE^*\psi^*\big)
\,,
\label{eq:psiinv}
\end{eqnarray}
which is canonical between the pair $(\phi_c,\Pi^c_\phi)$ and $(\sqrt2\,{\rm Re}\,\psi,\sqrt2\,{\rm Im}\,\psi)$, and yields the equal-time commutator,
\begin{equation}
\big[\hp(\eta,x^i),\hpd(\eta,y^i)\big]= \hbar \delta^3(x^i-y^i).
\label{eq:comm}
\end{equation}
Inserting \eqref{eq:psiinv} into \eqref{eq:Sc} gives
\begin{equation}
\begin{split}
S_\psi[\Phi_G,\Psi_G]&=\int_{\eta_1}^{\eta_2}
\!\dd\eta\int_{\Sigma_\eta}\!\dd^3x\biggl\{i\psi^*\psi'
-\frac{m_{\rm eff}c^2}{\hbar}\psi^*\Big(\frac{\hat\Omega}{m_{\rm eff}c}-1\Big)\psi
-\frac12\frac{m_{\rm eff}'}{m_{\rm eff}}{\rm Im}\Big[\cE^2\psi\frac{m_{\rm eff}^2c^2}{\hat\Omega^2}\psi\Big]
\\
&-\frac{m_{\rm eff}}{\hbar}[\Phi_G+3\Psi_G]\Big[\sqrt{\tfrac{\hat\Omega}{m_{\rm eff}c}}\,{\rm Im}(\cE\psi)\Big]^2
-\frac{m_{\rm eff}}{\hbar}[\Phi_G-3\Psi_G]\Big[\sqrt{\tfrac{m_{\rm eff}c}{\hat\Omega}}\,{\rm Re}(\cE\psi)\Big]^2
\\
&-\frac{\hbar}{m_{\rm eff}c^4}\big[(\cH'+2\cH^2)\Phi_G-3\cH'\Psi_G\big]
\Big[\sqrt{\tfrac{m_{\rm eff}c}{\hat\Omega}}\,{\rm Re}(\cE\psi)\Big]^2\\
&-\frac{\hbar}{m_{\rm eff}c^2}(\Phi_G-\Psi_G)\,\delta^{ij}\sqrt{\tfrac{m_{\rm eff}c}{\hat\Omega}}\,\partial_i{\rm Re}(\cE\psi)
\sqrt{\tfrac{m_{\rm eff}c}{\hat\Omega}}\,\partial_j{\rm Re}(\cE\psi)\\
&+\frac{2\cH}{c^2}[\Phi_G+3\Psi_G]\Big[\sqrt{\tfrac{m_{\rm eff}c}{\hat\Omega}}\,{\rm Re}(\cE\psi)\Big]
\Big[\sqrt{\tfrac{\hat\Omega}{m_{\rm eff}c}}\,{\rm Im}(\cE\psi)\Big]\biggr\}.
\end{split}
\label{eq:Spsi}
\end{equation}
The non-relativistic and adiabatic limits are taken together, with the expansion parameters
\begin{equation}
O\Big(\frac{\hbar\|\nabla\|}{mac}\Big)=\varepsilon_{\rm nr}\ll1
\,,
\qquad
O\Big(\frac{\hbar\cH}{mac^2},\frac{\hbar\cH'}{\cH mac^2}\Big)=\varepsilon_{\rm ad}\ll1
\,.
\label{eq:eps}
\end{equation}
For $\psi=\sqrt n\,e^{iS/\hbar}$ with slowly varying $n$, the operator $-i\hbar\nabla$ gives the comoving momentum $\nabla S=ma\boldsymbol v$, so $\varepsilon_{\rm nr}$ is of order $v/c$. The adiabatic parameter, $\varepsilon_{H/m}$ in Ref.~\cite{FP}, compares the expansion rate $H=\cH/a$ with the rest-mass frequency $mc^2/\hbar$. We keep the leading contributions in $\varepsilon_{\rm nr}$ and $\varepsilon_{\rm ad}$, drop terms of order $\varepsilon_g^2\varepsilon_{\rm nr}^2$ and $\varepsilon_g^2\varepsilon_{\rm ad}^2$, and keep terms of order $\varepsilon_g^2\varepsilon_{\rm ad}$ since they come with phase factors whose time derivative can reduce the order by one power. This gives
\begin{equation}
\begin{split}
S_\psi[\Phi_G,\Psi_G]\approx{}&\int_{\eta_1}^{\eta_2}
   \!\dd\eta\int_{\Sigma_\eta}\!\dd^3x\bigg\{i\psi^*\psi'
+\psi^*\Big(\frac{\hbar\Delta}{2ma}-\frac{ma}{\hbar}\Phi_G\Big)\psi\\
&\hskip 0.cm
+3\frac{ma}{\hbar}\Psi_G\,{\rm Re}(\cE^2\psi^2)
-\cH\Big(\frac12-\frac{\Phi_G+3\Psi_G}{c^2}\Big){\rm Im}(\cE^2\psi^2)\bigg\}
\,.
\end{split}
\label{eq:Snr}
\end{equation}
The terms containing $\cE^2\psi^2$ oscillate with the frequency $2mc^2/\hbar$, which is much larger than the rate $\cH/a$ at which everything else changes, and they average out {\color{blue} to zero}. In the equations for the correlators they multiply $\langle\hp\hp\rangle$ and $\langle\hpd\hpd\rangle$; a state in which these are negligible compared with $\langle\hpd\hp\rangle$ is called virialised in \cite{FP} (kinetic energy in field space equal on average to the potential energy), and there these correlators stay small if they are small initially. Dropping the oscillating terms, the only ones in which $c$ remains, and rescaling $\psi\to\psi/\sqrt\hbar$, so that $[\hp(\eta,\boldsymbol x),\hpd(\eta,\boldsymbol y)]=\delta^3(\boldsymbol x-\boldsymbol y)$ and $\hpd\hp$ is the number density, gives the action \eqref{eq:Snr2} of the main text.

\paragraph{Next order in $\varepsilon_{\rm ad}$.} At relative order $\varepsilon_{\rm ad}^2$, two contributions were dropped: the terms with $\hbar^2/c^4$ in $m_{\rm eff}$, and the term with $m_{\rm eff}'$ in \eqref{eq:Spsi}, which couples $\psi$ to $\psi^*$ through $\cE^2$ and contributes at second order once it is averaged over the fast oscillation. For a free mode of comoving wavenumber $k$, both are contained in the adiabatic solution $\phi_c\propto W^{-1/2}\exp(-i\int^\eta W\,\dd\bar\eta)$ of $\phi_c''+\omega^2\phi_c=0$, whose frequency at second adiabatic order is
\begin{equation}
W^2=\omega^2-\frac{\omega''}{2\omega}+\frac34\Big(\frac{\omega'}{\omega}\Big)^2,\qquad
\omega^2=\frac{m_{\rm eff}^2c^4}{\hbar^2}+c^2k^2
\,.
\label{eq:W2}
\end{equation}
Expanded in $\varepsilon_{\rm nr}$ and $\varepsilon_{\rm ad}$,
\begin{equation}
\begin{split}
\hbar W={}&mac^2-\frac{3\hbar^2}{8mac^2}\big(2\cH'+\cH^2\big)
+\frac{\hbar^2k^2}{2ma}\Big[1+\frac{\hbar^2}{m^2a^2c^4}\Big(\frac54\cH'-\frac98\cH^2\Big)\Big]
\,,
\end{split}
\label{eq:W}
\end{equation}
up to relative corrections of order $\varepsilon_{\rm nr}^4$, $\varepsilon_{\rm ad}^4$ and $\varepsilon_{\rm ad}^2\varepsilon_{\rm nr}^4$; keeping only $m_{\rm eff}$ would give a different bracket. The term of $\hbar W$ that does not depend on $k$ adds a common phase to $\psi$, which changes neither $\psi^\dagger\psi$ nor $\nabla S$. The bracket changes the coefficient of the kinetic term at relative order $\varepsilon_{\rm ad}^2$, and the coupling to $\Phi_G$ and $\Psi_G$ changes at the same order, through the term of \eqref{eq:Spsi} with $\cH'$ and $\cH^2$ and through the second-order average of the oscillating terms.

\noindent
{\bf The Vlasov--Poisson limit.} With these corrections the Schr\"odinger equation keeps the form \eqref{eq:schr}, with the kinetic term multiplied by the bracket in \eqref{eq:W}, a coupling to the potentials changed at relative order $\varepsilon_{\rm ad}^2$, and a common phase; the energy per particle that sources the constraint for $\Phi_G$ changes at the same order. The Wigner transform \eqref{eq:wigner} then obeys \eqref{eq:vlasov} with the same changes. All these changes are proportional to $\hbar^2/c^4$. In the classical limit $\hbar\to0$ they vanish together with the term of order $\hbar^2$ in \eqref{eq:vlasov}, and the distribution function $f$ obeys the Vlasov equation with the potential sourced through \eqref{eq:poisson} by the density 
$\int\frac{\dd^3p}{(2\pi\hbar)^3} f$, which is the Vlasov--Poisson system. They also vanish in the Newtonian limit $c\to\infty$.

\section{Appendix B: Simulations}
\label{sec:num}

We solve Eqs.~(\ref{eq:schr})--(\ref{eq:poisson 0}) using the split-step pseudo-spectral (kick--drift--kick) scheme employed by May and Springel for fuzzy dark matter~\cite{MS}. The box is periodic, and the runs go from $z_i=50$, with the initial power cut at $k=8\,h$/Mpc, to $z=3$. The baryons follow the dark matter: all matter sources the potential, with $\Omega_c$ replaced by $\Omega_m$ in Eq.~\eqref{eq:rho0}. The initial wave function~\eqref{eq:ss} is computed from the same realisation of the density and velocity fields as the initial conditions of the N-body code Gadget-4 \cite{G4}, which are set up at second order in Lagrangian perturbation theory \cite{CPS06}. Most SP runs take these fields at second order in Eulerian perturbation theory instead, and their spectra are converted to the Lagrangian initial conditions by a factor measured on one realisation. The SP background also contains radiation, which Gadget-4 leaves out, and the SP spectra are corrected for it.

The resolution $N$ means different things in the two methods. In Gadget-4, the matter in the box is divided into $N^3$ particles of equal mass. We use $256^3$ particles, and $384^3$ in one realisation of the larger box; the spectra of the two differ by at most 0.2\% up to $k=2.3\,h$/Mpc. In SP, $N^3$ is the number of grid points, with spacing $\Delta x=L/N$ in a box of side $L$. The grid has to resolve the phase $S/\hbar$ of $\hat\psi$ as well as the density, and the gradient of the phase gives the velocity, $\nabla \hat S=ma\hat{\boldsymbol v}$. Between neighbouring grid points the phase can change by at most $\pi$, so the grid represents velocities only up to,
\begin{equation}
v_{\rm crit}=\frac{\pi\hbar}{ma\Delta x}
\,.
\label{eq:vcrit}
\end{equation}
In other words, $\Delta x$ must be smaller than half the de Broglie wavelength of the fastest matter \cite{MS}. The fastest matter streams through the cores of the most massive haloes, at 700 to 1000~km/s in a box of $50\,h^{-1}$Mpc, and this sets the largest grid spacing for a given mass.

We test the grid by raising $v_{\rm crit}$ at fixed mass through 707, 883, 1060 and 1414~km/s at $z=3$. In a box of $25\,h^{-1}$Mpc, whose haloes are lighter, 707~km/s is enough: raising it to 1060~km/s changes the spectrum by at most 0.21\% up to $k\approx3\,h$/Mpc. In the $50\,h^{-1}$Mpc box the estimated change beyond 1414~km/s is 0.1\% or less, with an uncertainty of up to 0.6\%.

The limit $m\to\infty$ cannot be taken directly, because the de Broglie wavelength falls as $1/m$ and, by Eq.~\eqref{eq:vcrit}, the grid would have to be refined without bound. Instead we raise the mass in steps of $\sqrt2$ at fixed $m\Delta x$, so that all these runs have the same $v_{\rm crit}$: four masses from ${\color{blue}2.3}\times10^{-25}$~eV to $6.6\times10^{-25}$~eV on $512^3$ to $1440^3$ points, for one pair of the realisations described below. The change of the spectrum from one mass to the next decreases. Where the spectrum still depends on the mass, we fit $P(m)=P_\infty(1-Am^{-p})$ to the four masses in each $k$ bin and take $P_\infty$ as the limit; elsewhere we take the mean of the four. In the $25\,h^{-1}$Mpc box we go on to $1.9\times10^{-24}$~eV, where the last step in mass changes the spectrum by less than 0.3\% up to $k\approx2.3\,h$/Mpc.

For the power spectrum of Fig.~\ref{fig:main}, both codes use the same seven pairs of realisations in the $50\,h^{-1}$Mpc box. The two members of a pair have the same Fourier amplitudes, fixed to the linear spectrum, and opposite signs, which suppresses the cosmic variance of the mean spectrum \cite{AP}. SP is run at $m=4.7\times10^{-25}$~eV on $1024^3$ points, and the SP spectra of all seven pairs are multiplied by the factor $P_\infty/P_m$ of the pair computed at four masses. Both spectra are measured with the same estimator and corrected in the same way for the finite box. The error bars add in quadrature the scatter between the seven pairs and the uncertainties of the corrections: the extrapolation in mass, the finite box, the starting redshift and the cut of the initial power, and the conversions for the initial conditions and the radiation.

We measure the bispectrum of Eq.~\eqref{eq:B} with the FFT estimator of Refs.~\cite{Scocc,Sef}. It averages the product of three Fourier modes of the density contrast over all closed triangles with one side in each of three shells of wavenumbers; our shells have a width of $0.25\,h$/Mpc. For SP the density is $\hat\psi^\dagger\hat\psi$ on the grid; the Gadget-4 particles are assigned to a grid with the cloud-in-cell scheme and interlacing, and the window function is divided out \cite{Sef}. Figure~\ref{fig:bispec}(a) shows equilateral triangles. Figure~\ref{fig:bispec}(b) shows all triangle bins of the $50\,h^{-1}$Mpc box, 131 bins from nine shells between $0.19$ and $2.45\,h$/Mpc, against their largest side $k_{\max}$, together with the median over the bins with the same $k_{\max}$.

The bispectrum comes from one run in each box, at $4.7\times10^{-25}$~eV in the $50\,h^{-1}$Mpc box and at $1.9\times10^{-24}$~eV in the $25\,h^{-1}$Mpc box, both on $2048^3$ points. Its error bars are the changes of $B$ in the last measured steps in mass and in $v_{\rm crit}$, and in the $50\,h^{-1}$Mpc box also two small terms, for the conversion of the initial conditions and for the N-body resolution, added in quadrature. For the median, each of these changes is first replaced by its median over the bins with the same $k_{\max}$.

\bibliography{references}

@article{CSZ,
    author = "Cirelli, Marco and Strumia, Alessandro and Zupan, Jure",
    title = "{Dark Matter}",
    eprint = "2406.01705",
    archivePrefix = "arXiv",
    primaryClass = "hep-ph",
    doi = "10.21468/SciPostPhysRev.1",
    journal = "SciPost Phys. Rev.",
    volume = "1",
    year = "2026"
}

@article{BT,
    author = "Bertone, Gianfranco and Tait, Tim M. P.",
    title = "{A new era in the search for dark matter}",
    eprint = "1810.01668",
    archivePrefix = "arXiv",
    primaryClass = "astro-ph.CO",
    doi = "10.1038/s41586-018-0542-z",
    journal = "Nature",
    volume = "562",
    number = "7725",
    pages = "51--56",
    year = "2018"
}

@article{BD,
    author = "Boveia, Antonio and Doglioni, Caterina",
    title = "{Dark Matter Searches at Colliders}",
    eprint = "1810.12238",
    archivePrefix = "arXiv",
    primaryClass = "hep-ex",
    doi = "10.1146/annurev-nucl-101917-021008",
    journal = "Ann. Rev. Nucl. Part. Sci.",
    volume = "68",
    pages = "429--459",
    year = "2018"
}

@article{APPEC,
    author = "Billard, Julien and others",
    title = "{Direct detection of dark matter{\textemdash}APPEC committee report}",
    eprint = "2104.07634",
    archivePrefix = "arXiv",
    primaryClass = "hep-ex",
    doi = "10.1088/1361-6633/ac5754",
    journal = "Rept. Prog. Phys.",
    volume = "85",
    number = "5",
    pages = "056201",
    year = "2022"
}

@article{LZ,
    author = "Aalbers, J. and others",
    collaboration = "LZ",
    title = "{Dark Matter Search Results from 4.2{\,}{\,}Tonne-Years of Exposure of the LUX-ZEPLIN (LZ) Experiment}",
    eprint = "2410.17036",
    archivePrefix = "arXiv",
    primaryClass = "hep-ex",
    reportNumber = "FERMILAB-PUB-24-0796-V",
    doi = "10.1103/4dyc-z8zf",
    journal = "Phys. Rev. Lett.",
    volume = "135",
    number = "1",
    pages = "011802",
    year = "2025"
}

@article{DESI,
    author = "Abdul Karim, M. and others",
    collaboration = "DESI",
    title = "{DESI DR2 results. II. Measurements of baryon acoustic oscillations and cosmological constraints}",
    eprint = "2503.14738",
    archivePrefix = "arXiv",
    primaryClass = "astro-ph.CO",
    reportNumber = "FERMILAB-PUB-25-0169-PPD",
    doi = "10.1103/tr6y-kpc6",
    journal = "Phys. Rev. D",
    volume = "112",
    number = "8",
    pages = "083515",
    year = "2025"
}

@article{Euclid,
    author = "Mellier, Y. and others",
    collaboration = "Euclid",
    title = "{Euclid - I. Overview of the Euclid mission}",
    eprint = "2405.13491",
    archivePrefix = "arXiv",
    primaryClass = "astro-ph.CO",
    doi = "10.1051/0004-6361/202450810",
    journal = "Astron. Astrophys.",
    volume = "697",
    pages = "A1",
    year = "2025"
}

@article{LSST,
    author = "Ivezi{\'c}, {\v{Z}}eljko and others",
    collaboration = "LSST",
    title = "{LSST: from Science Drivers to Reference Design and Anticipated Data Products}",
    eprint = "0805.2366",
    archivePrefix = "arXiv",
    primaryClass = "astro-ph",
    reportNumber = "SLAC-PUB-16076",
    doi = "10.3847/1538-4357/ab042c",
    journal = "Astrophys. J.",
    volume = "873",
    number = "2",
    pages = "111",
    year = "2019"
}

@article{AH,
    author = "Angulo, Raul E. and Hahn, Oliver",
    title = "{Large-scale dark matter simulations}",
    eprint = "2112.05165",
    archivePrefix = "arXiv",
    primaryClass = "astro-ph.CO",
    doi = "10.1007/s41115-021-00013-z",
    journal = "Liv. Rev. Comput. Astrophys.",
    volume = "8",
    number = "1",
    pages = "1",
    year = "2022"
}

@article{WK,
    author = "Widrow, Lawrence M. and Kaiser, Nick",
    title = {{Using the Schr{\"o}dinger equation to simulate collisionless matter}},
    reportNumber = "CITA-93-17",
    journal = "Astrophys. J. Lett.",
    volume = "416",
    pages = "L71--L74",
    year = "1993"
}

@article{UKH,
    author = "Uhlemann, Cora and Kopp, Michael and Haugg, Thomas",
    title = {{Schr{\"o}dinger method as $N$-body double and UV completion of dust}},
    eprint = "1403.5567",
    archivePrefix = "arXiv",
    primaryClass = "astro-ph.CO",
    doi = "10.1103/PhysRevD.90.023517",
    journal = "Phys. Rev. D",
    volume = "90",
    number = "2",
    pages = "023517",
    year = "2014"
}

@article{KVS,
    author = "Kopp, Michael and Vattis, Kyriakos and Skordis, Constantinos",
    title = {{Solving the Vlasov equation in two spatial dimensions with the Schr{\"o}dinger method}},
    eprint = "1711.00140",
    archivePrefix = "arXiv",
    primaryClass = "astro-ph.CO",
    doi = "10.1103/PhysRevD.96.123532",
    journal = "Phys. Rev. D",
    volume = "96",
    number = "12",
    pages = "123532",
    year = "2017"
}

@article{GK18,
    author = "Garny, Mathias and Konstandin, Thomas",
    title = {{Gravitational collapse in the Schr{\"o}dinger-Poisson system}},
    eprint = "1710.04846",
    archivePrefix = "arXiv",
    primaryClass = "astro-ph.CO",
    reportNumber = "DESY-17-162",
    doi = "10.1088/1475-7516/2018/01/009",
    journal = "JCAP",
    volume = "01",
    pages = "009",
    year = "2018"
}

@article{Mocz,
    author = "Mocz, Philip and Lancaster, Lachlan and Fialkov, Anastasia and Becerra, Fernando and Chavanis, Pierre-Henri",
    title = {{Schr{\"o}dinger-Poisson{\textendash}Vlasov-Poisson correspondence}},
    eprint = "1801.03507",
    archivePrefix = "arXiv",
    primaryClass = "astro-ph.CO",
    doi = "10.1103/PhysRevD.97.083519",
    journal = "Phys. Rev. D",
    volume = "97",
    number = "8",
    pages = "083519",
    year = "2018"
}

@article{GKR,
    author = "Garny, Mathias and Konstandin, Thomas and Rubira, Henrique",
    title = {{The Schr{\"o}dinger-Poisson method for Large-Scale Structure}},
    eprint = "1911.04505",
    archivePrefix = "arXiv",
    primaryClass = "astro-ph.CO",
    reportNumber = "DESY-19-176",
    doi = "10.1088/1475-7516/2020/04/003",
    journal = "JCAP",
    volume = "04",
    pages = "003",
    year = "2020"
}

@article{FP,
    author = "Friedrich, Pavel and Prokopec, Tomislav",
    title = "{Field-theoretic approach to large-scale structure formation}",
    eprint = "1909.10049",
    archivePrefix = "arXiv",
    primaryClass = "gr-qc",
    doi = "10.1103/PhysRevD.100.103527",
    journal = "Phys. Rev. D",
    volume = "100",
    number = "10",
    pages = "103527",
    year = "2019"
}

@article{HBG,
    author = "Hu, Wayne and Barkana, Rennan and Gruzinov, Andrei",
    title = "{Cold and fuzzy dark matter}",
    eprint = "astro-ph/0003365",
    archivePrefix = "arXiv",
    doi = "10.1103/PhysRevLett.85.1158",
    journal = "Phys. Rev. Lett.",
    volume = "85",
    pages = "1158--1161",
    year = "2000"
}

@article{HOTW,
    author = "Hui, Lam and Ostriker, Jeremiah P. and Tremaine, Scott and Witten, Edward",
    title = "{Ultralight scalars as cosmological dark matter}",
    eprint = "1610.08297",
    archivePrefix = "arXiv",
    primaryClass = "astro-ph.CO",
    doi = "10.1103/PhysRevD.95.043541",
    journal = "Phys. Rev. D",
    volume = "95",
    number = "4",
    pages = "043541",
    year = "2017"
}

@article{MS,
    author = "May, Simon and Springel, Volker",
    title = "{Structure formation in large-volume cosmological simulations of fuzzy dark matter: impact of the non-linear dynamics}",
    eprint = "2101.01828",
    archivePrefix = "arXiv",
    primaryClass = "astro-ph.CO",
    doi = "10.1093/mnras/stab1764",
    journal = "Mon. Not. Roy. Astron. Soc.",
    volume = "506",
    number = "2",
    pages = "2603--2618",
    year = "2021"
}

@article{LHB,
    author = "Li, Xinyu and Hui, Lam and Bryan, Greg L.",
    title = "{Numerical and Perturbative Computations of the Fuzzy Dark Matter Model}",
    eprint = "1810.01915",
    archivePrefix = "arXiv",
    primaryClass = "astro-ph.CO",
    doi = "10.1103/PhysRevD.99.063509",
    journal = "Phys. Rev. D",
    volume = "99",
    number = "6",
    pages = "063509",
    year = "2019"
}

@article{CLASS,
    author = "Blas, Diego and Lesgourgues, Julien and Tram, Thomas",
    title = "{The Cosmic Linear Anisotropy Solving System (CLASS) II: Approximation schemes}",
    eprint = "1104.2933",
    archivePrefix = "arXiv",
    primaryClass = "astro-ph.CO",
    reportNumber = "CERN-PH-TH-2011-082, LAPTH-010-11",
    doi = "10.1088/1475-7516/2011/07/034",
    journal = "JCAP",
    volume = "07",
    pages = "034",
    year = "2011"
}

@article{EE2,
    author = "Knabenhans, M. and others",
    collaboration = "Euclid",
    title = "{Euclid preparation: IX. EuclidEmulator2 {\textendash} power spectrum emulation with massive neutrinos and self-consistent dark energy perturbations}",
    eprint = "2010.11288",
    archivePrefix = "arXiv",
    primaryClass = "astro-ph.CO",
    doi = "10.1093/mnras/stab1366",
    journal = "Mon. Not. Roy. Astron. Soc.",
    volume = "505",
    number = "2",
    pages = "2840--2869",
    year = "2021"
}

@article{G4,
    author = {Springel, Volker and Pakmor, R{\"u}diger and Zier, Oliver and Reinecke, Martin},
    title = "{Simulating cosmic structure formation with the GADGET-4 code}",
    eprint = "2010.03567",
    archivePrefix = "arXiv",
    primaryClass = "astro-ph.IM",
    doi = "10.1093/mnras/stab1855",
    journal = "Mon. Not. Roy. Astron. Soc.",
    volume = "506",
    number = "2",
    pages = "2871--2949",
    year = "2021"
}

@article{GP,
    author = "Guth, Alan H. and Pi, So-Young",
    title = "{The Quantum Mechanics of the Scalar Field in the New Inflationary Universe}",
    reportNumber = "MIT-CTP-1246",
    doi = "10.1103/PhysRevD.32.1899",
    journal = "Phys. Rev. D",
    volume = "32",
    pages = "1899--1920",
    year = "1985"
}

@article{PS,
    author = "Polarski, David and Starobinsky, Alexei A.",
    title = "{Semiclassicality and decoherence of cosmological perturbations}",
    eprint = "gr-qc/9504030",
    archivePrefix = "arXiv",
    reportNumber = "LMPM-95-4",
    doi = "10.1088/0264-9381/13/3/006",
    journal = "Class. Quant. Grav.",
    volume = "13",
    pages = "377--392",
    year = "1996"
}

@article{AB,
    author = "Aarts, Gert and Berges, Juergen",
    title = "{Classical aspects of quantum fields far from equilibrium}",
    eprint = "hep-ph/0107129",
    archivePrefix = "arXiv",
    reportNumber = "HD-THEP-01-28",
    doi = "10.1103/PhysRevLett.88.041603",
    journal = "Phys. Rev. Lett.",
    volume = "88",
    pages = "041603",
    year = "2002"
}

@article{Berges,
    author = "Berges, Juergen",
    editor = "Bracco, Mirian and Chiapparini, Marcelo and Ferreira, Erasmo and Kodama, Takeshi",
    title = "{Introduction to nonequilibrium quantum field theory}",
    eprint = "hep-ph/0409233",
    archivePrefix = "arXiv",
    doi = "10.1063/1.1843591",
    journal = "AIP Conf. Proc.",
    volume = "739",
    number = "1",
    pages = "3--62",
    year = "2004"
}

@article{Pol,
    author = "Polkovnikov, Anatoli",
    title = "{Phase Space Representation of Quantum Dynamics}",
    eprint = "0905.3384",
    archivePrefix = "arXiv",
    primaryClass = "cond-mat.stat-mech",
    doi = "10.1016/j.aop.2010.02.006",
    journal = "Annals Phys.",
    volume = "325",
    pages = "1790--1852",
    year = "2010"
}

@article{EZKA,
    author = "Eberhardt, Andrew and Zamora, Alvaro and Kopp, Michael and Abel, Tom",
    title = "{Classical field approximation of ultralight dark matter: Quantum break times, corrections, and decoherence}",
    eprint = "2310.07119",
    archivePrefix = "arXiv",
    primaryClass = "astro-ph.CO",
    doi = "10.1103/PhysRevD.109.083527",
    journal = "Phys. Rev. D",
    volume = "109",
    number = "8",
    pages = "083527",
    year = "2024"
}

@article{CPS06,
    author = "Crocce, M. and Pueblas, S. and Scoccimarro, R.",
    title = "{Transients from Initial Conditions in Cosmological Simulations}",
    eprint = "astro-ph/0606505",
    archivePrefix = "arXiv",
    doi = "10.1111/j.1365-2966.2006.11040.x",
    journal = "Mon. Not. Roy. Astron. Soc.",
    volume = "373",
    pages = "369--381",
    year = "2006"
}

@article{AP,
    author = "Angulo, Raul E. and Pontzen, Andrew",
    title = "{Cosmological $N$-body simulations with suppressed variance}",
    eprint = "1603.05253",
    archivePrefix = "arXiv",
    primaryClass = "astro-ph.CO",
    doi = "10.1093/mnrasl/slw098",
    journal = "Mon. Not. Roy. Astron. Soc.",
    volume = "462",
    number = "1",
    pages = "L1--L5",
    year = "2016"
}

@article{Scocc,
    author = "Scoccimarro, Roman",
    title = "{Fast Estimators for Redshift-Space Clustering}",
    eprint = "1506.02729",
    archivePrefix = "arXiv",
    primaryClass = "astro-ph.CO",
    doi = "10.1103/PhysRevD.92.083532",
    journal = "Phys. Rev. D",
    volume = "92",
    number = "8",
    pages = "083532",
    year = "2015"
}

@article{Sef,
    author = "Sefusatti, Emiliano and Crocce, Martin and Scoccimarro, Roman and Couchman, Hugh",
    title = "{Accurate Estimators of Correlation Functions in Fourier Space}",
    eprint = "1512.07295",
    archivePrefix = "arXiv",
    primaryClass = "astro-ph.CO",
    doi = "10.1093/mnras/stw1229",
    journal = "Mon. Not. Roy. Astron. Soc.",
    volume = "460",
    number = "4",
    pages = "3624--3636",
    year = "2016"
}

@article{Kalia,
    author = "Kalia, Saarik",
    title = "{Probing the state of ultralight dark matter via its density fluctuations}",
    eprint = "2504.16990",
    archivePrefix = "arXiv",
    primaryClass = "hep-ph",
    reportNumber = "UMN-TH-4421/25",
    doi = "10.1103/jyq8-3lz1",
    journal = "Phys. Rev. D",
    volume = "113",
    number = "4",
    pages = "043534",
    year = "2026"
}

@article{Brandenberger:1992sr,
    author = "Brandenberger, Robert H. and Mukhanov, Viatcheslav F. and Prokopec, T.",
    title = "{Entropy of a classical stochastic field and cosmological perturbations}",
    eprint = "astro-ph/9206005",
    archivePrefix = "arXiv",
    reportNumber = "BROWN-HET-859, NSF-ITP-92-125",
    doi = "10.1103/PhysRevLett.69.3606",
    journal = "Phys. Rev. Lett.",
    volume = "69",
    pages = "3606--3609",
    year = "1992"
}

@article{Brandenberger:1992jh,
    author = "Brandenberger, Robert H. and Prokopec, T. and Mukhanov, Viatcheslav F.",
    title = "{The Entropy of the gravitational field}",
    eprint = "gr-qc/9208009",
    archivePrefix = "arXiv",
    reportNumber = "BROWN-HET-849, NSF-ITP-93-106I",
    doi = "10.1103/PhysRevD.48.2443",
    journal = "Phys. Rev. D",
    volume = "48",
    pages = "2443--2455",
    year = "1993"
}

@article{Prokopec:1992ia,
    author = "Prokopec, Tomislav",
    title = "{Entropy of the squeezed vacuum}",
    reportNumber = "BROWN-HET-861, NSF-ITP-92-99",
    doi = "10.1088/0264-9381/10/11/012",
    journal = "Class. Quant. Grav.",
    volume = "10",
    pages = "2295--2306",
    year = "1993"
}

@article{Belgacem:2022fui,
    author = "Belgacem, Enis and Prokopec, Tomislav",
    title = "{Spatial correlations of dark energy from quantum fluctuations during inflation}",
    eprint = "2209.01601",
    archivePrefix = "arXiv",
    primaryClass = "gr-qc",
    doi = "10.1103/PhysRevD.106.123514",
    journal = "Phys. Rev. D",
    volume = "106",
    number = "12",
    pages = "123514",
    year = "2022"
}

\end{document}